\documentclass[10pt,conference]{IEEEtran}
\IEEEoverridecommandlockouts
\usepackage{cite}
\usepackage{amsmath,amssymb,amsfonts}
\usepackage{algorithmic}
\usepackage{graphicx}
\usepackage{textcomp}
\usepackage{xcolor}
\usepackage{placeins}
\usepackage{array}
\usepackage{tabularx}
\usepackage{multirow}
\usepackage{hyperref}
\usepackage{xurl}
\usepackage{comment}
\usepackage{makecell}
\usepackage{adjustbox}
\usepackage{threeparttable}
\usepackage[most]{tcolorbox}
\makeatletter
\def\endthebibliography{%
  \def\@noitemerr{\@latex@warning{Empty `thebibliography' environment}}%
  \endlist
}
\usepackage{multirow}

\usepackage{booktabs}

\usepackage{array}
\newcolumntype{P}[1]{>{\centering\arraybackslash}p{#1}}
\newcolumntype{M}[1]{>{\centering\arraybackslash}m{#1}}

\makeatletter
\def\endthebibliography{%
  \def\@noitemerr{\@latex@warning{Empty `thebibliography' environment}}%
  \endlist
}

\usepackage{eso-pic}

\graphicspath{ {figures/} }

\makeatletter

\begin{document}



\title{The Road to Merge: Factors and Early Predictors of Acceptance for Agent-Authored Pull Requests}

\author{
\IEEEauthorblockN{S M Mahedy Hasan, Minhaz F. Zibran}
\IEEEauthorblockA{
Department of Computer Science\\
Idaho State University, USA\\
smmahedyhasan@isu.edu, zibran@isu.edu
}
}
\maketitle

\begin{abstract} 
The growing number of agent-authored pull requests (PRs) may increase the review workload of open-source software (OSS) maintainers. Predicting their outcomes at submission time could help maintainers prioritize reviews and practitioners assess the likelihood of their PRs being merged. To examine this, we analyze 65,745 agent-authored PRs and develop machine learning (ML) models to predict merge outcomes using submission-time PR-level, contributor-level, repository-level, and semantic features. Our selected Light Gradient Boosting Machine (LightGBM) model achieves an area under the receiver operating characteristic curve (AUC) of 0.84, although rejected PRs remain more difficult to identify. Beyond overall prediction performance, we examine how well the models generalize to PRs from unseen repositories, unseen coding agents, and later periods. We observe that prediction performance declines significantly for PRs from unseen coding agents. We also examine the contribution of the four feature groups and find that combining them improves prediction performance. To better understand the factors linked to merge outcomes, we further analyze submission-time characteristics and find that PR descriptions, issue references, and documentation changes are significantly linked to higher merge odds.
\end{abstract}


\section{Introduction}\label{sec: intro}
In \textit{open-source software (OSS)} projects, pull requests (PRs) support collaboration among distributed developers~\cite{gousios2014exploratory}. 
Traditionally, human developers contribute to a PR by changing code, documenting their rationale, and submitting PRs for review. However, artificial intelligence (AI) coding agents have started to automate these steps. 

In 2023, tools such as \textit{Sweep AI} could automatically generate code changes and open PRs based on tasks described in GitHub issues~\cite{tizkova2023sweep}. Since then, agent-assisted contributions have grown substantially.
%
%
By November 2025, coding agents such as \textit{OpenAI Codex, Google Jules, Devin, GitHub Copilot, Claude Code, and Cursor} had collectively authored \emph{2.74 million PRs} on GitHub~\cite{li2025rise,openai_codex,google_jules,cognition_devin,github_copilot,anthropic_claude_code,cursor}. By March 2026, this number increased to \emph{7.4 million}~\cite{li2025rise}. 
%
%
This growth, at times, can be better perceived with respect to the individual developers' PR contributions. In the \textit{OpenHFT/Chronicle-Wire} project, for example, a developer submitted 164 Codex-assisted PRs in just \emph{five days} (May 30--June 03, 2025) while the same developer had submitted only 176 PRs over the preceding \emph{3.5 years}~\cite{li2025rise}.
%

Such rapid growth of agent-authored PRs also causes a sharp increase in review workload that demands substantial effort~\cite{li2025rise,rigby2014peer,pansuriya2026predicting} and time~\cite{zhang2022pull,yu2015wait}, while delayed reviews often cause communication problems and complicated merge conflicts~\cite{maddila2019predicting}.  

Information available when a PR is fresh (i.e., just submitted and open) may help maintainers manage incoming contributions~\cite{chen2025predictor,pansuriya2026predicting}. In addition to the PR's initial characteristics, the contributor's previous contributions and the repository's PR history may provide useful context~\cite{zhang2022pull2}. 
These characteristics should help predict whether a PR will be merged or rejected. Such predictions should be helpful in managing review efforts within limits. For example, a reviewer operating on a tight schedule may prioritize review of PRs having a high likelihood of acceptance. 
Albeit, we do not suggest that these predictions replace actual review.

PR submitters (i.e., human practitioners or AI agents) will also benefit from both the early predictions and the analysis of PR acceptance factors. Early predictions will help identify PRs susceptible to rejection. Then, factor analysis would reveal the PR characteristics associated with acceptance/rejection. Upon learning these characteristics, the PR submitters will be able to revise the PRs to increase their chances of acceptance.  As a result, PR reviewers will also deal with fewer PRs with higher chances of acceptance. Thus, the entire process involving PR submission and review will become more optimized and efficient.


A few earlier studies~\cite{zhang2022pull2,gousios2014exploratory,kononenko2018studying,tsay2014influence,pooput2018finding,kudrjavets2022mining,baysal2016investigating,soares2015acceptance,lenarduzzi2021does,silva2016does,iyer2019effects} attempted to identify factors associated with PR acceptance. However, nearly all the prior work dealt with human-authored PRs, and it remains unclear how well their findings apply to agent-authored contributions given that agent-authored PRs may differ in their characteristics, review requirements, and acceptance patterns~\cite{horikawa2025agentic}. 
Thus, it is important to understand \textbf{how well the submission-time information can predict the outcomes of agent-authored PRs and which factors are associated with their acceptance.}
Towards this goal, 
we address the following research questions (RQs):

\textbf{RQ1:} \textit{How accurately and reliably can submission-time information predict the acceptance of agent-authored PRs?}

--- 
A useful prediction model should accurately identify both outcomes and provide reliable probability estimates. Prediction errors may also vary across coding agents. The answer to this RQ will help determine whether early predictions are reliable enough to be of practical significance. 

\textbf{RQ2:} \textit{How well do the prediction models generalize to unseen repositories, unseen coding agents, and later PRs?}

--- Repositories differ in their review practices, and coding agents may produce contributions with different characteristics. These patterns may also change over time. Models that perform well on familiar data may therefore struggle with unseen repositories, different coding agents, or later PRs. This raises the question of how well the prediction models generalize across these conditions.

\textbf{RQ3:} \textit{How much does each feature profile contribute to predicting the outcomes of agent-authored PRs?}

--- Feature profiles that group similar/related aspects of a PR vary in their data and computational requirements. Some profiles may provide useful predictions independently, while others may improve performance when combined. Standalone and ablation analyses aim to identify which feature profiles contribute the most to prediction performance.

\textbf{RQ4:} \textit{Which factors are associated with the acceptance of agent-authored PRs?}

--- Identification of the influencing factors will help developers instruct coding agents about which aspects of a PR to emphasize for an increased chance of acceptance. Coding agent builders may also use these findings to spot areas where their tools need improvement.

To answer these RQs, we analyze 65,745 agent-authored PRs from the \textit{AIDev} dataset~\cite{li2025rise}. For each PR, we collect four groups of features available when the PR is just submitted: PR-level, contributor-level (C), repository-level (R), and deep semantic features (S). Through predictive and regression modeling, we investigate the potential of early-stage prediction and the factors related to PR acceptance. The main contributions of this work are as follows:

\begin{itemize}
    \item We demonstrate the potential of early-stage prediction for agent-authored PRs, and our selected LGBM model achieves an AUC of 0.84.

    \item We provide empirical evidence on how well prediction models generalize to PRs from unseen repositories, unseen coding agents, and different time periods.

    \item We examine the contributions of four feature profiles to prediction performance. Repository-level features achieve the highest standalone balanced accuracy (BA), while PR-level features contribute most when combined with other profiles. Overall, combining feature profiles improves prediction performance.

    \item We identify factors significantly associated with PR acceptance. In particular, PRs with descriptions, issue references, or documentation changes have higher odds of being merged.
\end{itemize}

The remainder of this paper is organized as follows. Section~\ref{sec: study design} describes the research workflow, dataset, feature selection and extraction, and data preprocessing. Section~\ref{sec: experiments} presents the experimental setup and results. Section~\ref{sec: implication} discusses the implications of our findings. Section~\ref{sec: threats} addresses threats to validity. In Section~\ref{sec: works}, we discuss related work in the literature and how our work distinguishes and contributes to the current state of the art. Finally,  Section~\ref{sec: conclusion} concludes the paper.

\section{Study Design}\label{sec: study design}
\begin{figure}[htbp]
    \centering
    \includegraphics[scale=0.45]{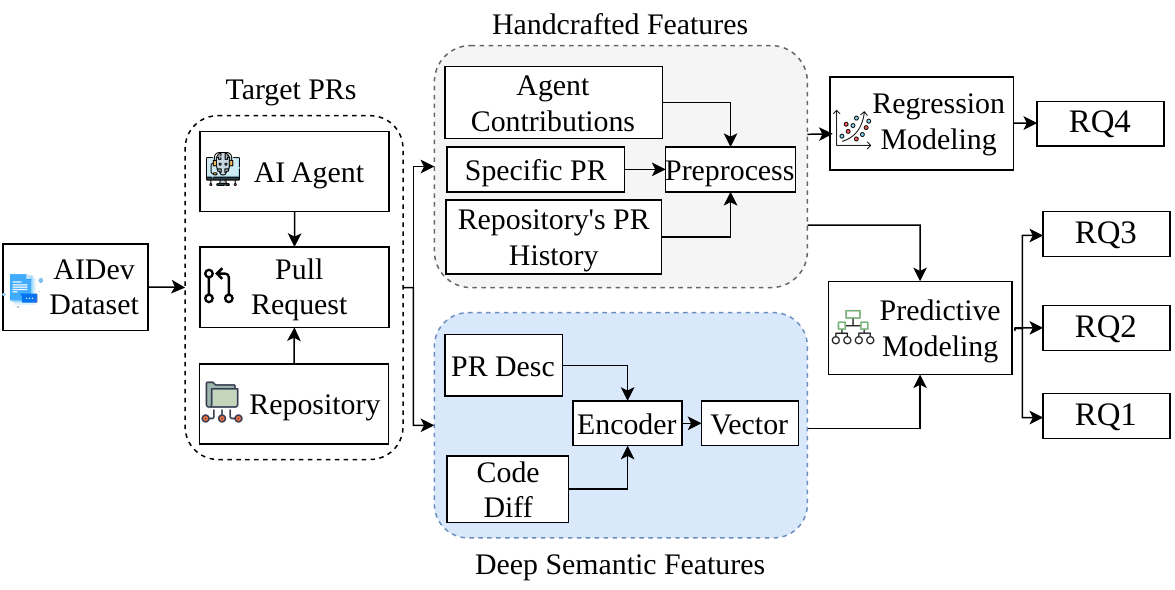}
    \caption{Sequential workflow of the research}
    \label{fig:workflow}
\end{figure}

Figure~\ref{fig:workflow} illustrates the overall workflow of our study as we describe all the procedural steps in the following sections. 

\subsection{Dataset and Data Collection}
For our study, we utilize the AIDev dataset \cite{li2025rise}, which contains approximately 2.7 million PRs authored by six AI coding agents: OpenAI Codex \cite{openai_codex}, Google Jules \cite{google_jules}, Devin \cite{cognition_devin}, GitHub Copilot \cite{github_copilot}, Claude Code \cite{anthropic_claude_code}, and Cursor \cite{cursor}. We first restrict our analysis to repositories with more than 100 GitHub stars, as these repositories are more likely to have active development and code review activity \cite{rabbi2026insights}. This step yields 5,851 repositories. 

From these repositories, we select 65,745 PRs with known outcomes, including 48,451 merged and 17,294 rejected PRs. We classify PRs as merged if their changes are integrated into the target repository. PRs closed without merging are classified as rejected. Table~\ref{tab:agent_pr_distribution} shows the distribution of merged and rejected PRs across the six coding agents. It contains more merged PRs than rejected PRs, indicating a class imbalance between the two outcomes. The dataset is actively maintained; we use the version last updated in November 2025.

\begin{table}[htbp]
\centering
\caption{Distribution of accepted and rejected PRs}
\label{tab:agent_pr_distribution}
\begin{tabular}{|l|r|r|r|}
\hline
\textbf{Coding agent} & \textbf{Merge} & \textbf{Reject} & \textbf{Total} \\
\hline
\noalign{\vskip 2pt}
\hline
Claude Code    & 1,271  & 406    & 1,677  \\
\hline
GitHub Copilot & 11,935 & 7,803  & 19,738 \\
\hline
Cursor         & 2,127  & 1,445  & 3,572  \\
\hline
Devin          & 3,400  & 2,604  & 6,004  \\
\hline
Google Jules   & 283    & 129    & 412    \\
\hline
OpenAI Codex   & 29,435 & 4,907  & 34,342 \\
\hline
\textbf{Total} & \textbf{48,451} & \textbf{17,294} & \textbf{65,745} \\
\hline
\end{tabular}
\end{table}

Note that the AIDev dataset does not contain all the information required for our analysis. In particular, metadata for most PRs includes information about additional commits and code changes made after the PR was opened, often in response to reviewer feedback. Therefore, we utilize the GitHub API~\cite{github_rest_api} and local repository clones to collect PR-level attributes at the time each PR was opened, along with contributor-level and repository-level attributes available before the PR was opened. This approach prevents information leakage by excluding changes and historical events that occurred after each PR was opened.

\subsection{Feature Selection and Extraction}
We select handcrafted features (i.e., contributor-level, PR-level, repository-level) based on prior studies that analyze factors associated with human-authored PR outcomes~\cite{chen2025predictor,dey2020effect,tsay2014influence,gousios2014exploratory,pooput2018finding,kononenko2018studying,zhang2022pull}. The PR-level (PR) profile captures the initial characteristics of a PR. The contributor-level (C) profile presents the contributor's (agents) prior activity in the same repository. The repository-level (R) profile captures the project's characteristics and historical PR activity.
Table~\ref{tab:features} lists the selected features, their definitions, and the rationale for their inclusion.

\begin{figure}[htbp]
    \centering
    \includegraphics[scale=0.65]{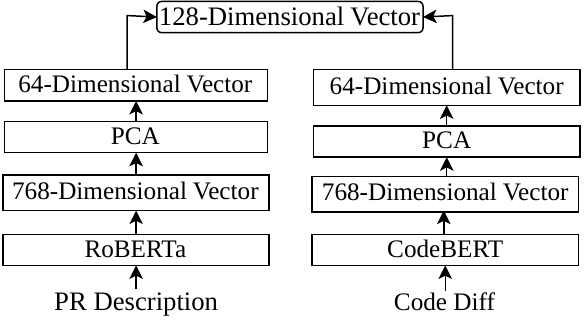}
    \caption{Deep semantic feature extraction}
    \label{fig:encoding}
\end{figure}

In addition to these handcrafted features, we also extract deep semantic (S) features from PR descriptions and code changes. We employ pretrained RoBERTa~\cite{liu2019roberta} and CodeBERT~\cite{feng2020codebert} models to encode the initial PR descriptions and code diffs, respectively. We select RoBERTa because it learns contextual representations of natural language~\cite{liu2019roberta}, while CodeBERT is pretrained on source code and natural language, making it suitable for representing code changes. Figure~\ref{fig:encoding} illustrates this process.

Prior studies have shown that pretrained language models can serve as fixed feature extractors without task-specific fine-tuning~\cite{devlin2019bert,peters2019tune}. Following this approach, we keep RoBERTa and CodeBERT frozen and use their pretrained representations to extract semantic features from PR descriptions and code changes~\cite{feng2020codebert,devlin2019bert,peters2019tune,zhao2023get}. Both pretrained models have a hidden layer size of 768, and therefore each model produces a 768-dimensional embedding vector.

The RoBERTa and CodeBERT embeddings together contain 1,536 dimensions, which can increase the complexity of ML prediction models and their risk of overfitting~\cite{hughes1968mean,guyon2003introduction,hua2005optimal}. To reduce dimensionality while preserving variance, we apply principal component analysis (PCA), an unsupervised dimensionality reduction method, separately to the RoBERTa and CodeBERT embeddings~\cite{abdi2010principal}. We consider 8, 16, 32, and 64 principal components for each embedding and select 64 components for both embeddings based on cumulative explained variance~\cite{jolliffe2016principal}. Finally, we concatenate the reduced embeddings to obtain a 128-dimensional semantic feature vector for each PR. 

\begin{table*}[htbp]
\centering
\caption{Summary of selected features with rationale}
\label{tab:features}

\begingroup
\setlength{\tabcolsep}{4pt}

\begin{tabularx}{\textwidth}{|
    >{\centering\arraybackslash}p{0.05\textwidth}|
    >{\raggedright\arraybackslash}p{0.12\textwidth}|
    p{0.25\textwidth}|
    >{\raggedright\arraybackslash}p{0.05\textwidth}|
    X|
}
\hline
\textbf{Profile}
& \textbf{Feature name}
& \textbf{Description}
& \textbf{Type}
& \textbf{Rationale} \\
\hline
\noalign{\vskip 3pt}
\hline
\multirow[c]{5}{*}[-30pt]{%
    \rotatebox[origin=c]{90}{\scriptsize Contributor (C)}%
}
& first\_pr
& Whether is the first PR in the repository
& Binary
& New contributors may face lower acceptance due to unfamiliarity with project conventions and limited prior trust \cite{zhang2022pull2,chen2025predictor,rabbi2026insights}. \\
\cline{2-5}

& num\_prs\_repo
& $\#$ of PRs submitted by the agent in the repository
& Numeric
& The number of PRs may indicate the agent's familiarity with the repository's review practices and requirements \cite{kononenko2018studying,chen2025predictor}. \\
\cline{2-5}

& num\_commits\_repo
& $\#$ of commits by the agent in the repository
& Numeric
& A large number of prior commits may influence maintainers' confidence in accepting its next PR \cite{dey2020effect}. \\
\cline{2-5}

& num\_acc\_prs\_repo
& $\#$ of PRs merged by the agent in the repository
& Numeric
& It indicates that the repository has integrated the agent's contributions, and some of its submissions met the repository's requirements \cite{chen2025predictor}. \\
\cline{2-5}

& num\_rej\_prs\_repo
& $\#$ of PRs rejected by the agent in the repository
& Numeric
& It indicates that some of its submissions did not meet the repository's requirements \cite{chen2025predictor}. \\
\hline

\multirow[c]{9}{*}[-50pt]{%
    \rotatebox[origin=c]{90}{\scriptsize Repository (R)}%
}
& repo\_age
& Age of repository in days
& Numeric
& Mature repositories tend to have more established workflows and norms, which can influence acceptance \cite{chen2025predictor,zhang2022pull2}. \\
\cline{2-5}

& num\_stars
& $\#$ of GitHub stars of the repository
& Numeric
& Repositories with more stars may attract greater community attention and often undergo stricter reviews \cite{zhang2022pull2,rabbi2026insights}. \\
\cline{2-5}

& num\_forks
& $\#$ of forks of the repository
& Numeric
& Repositories with many forks show high engagement, which may boost activity but add review backlogs \cite{zhang2022pull2,rabbi2026insights}. \\
\cline{2-5}

& num\_prs
& $\#$ of distinct PRs in the repository
& Numeric
& The number of prior PRs may reflect repository popularity, which may influence acceptance decisions \cite{dey2020effect}. \\
\cline{2-5}

& num\_acc\_prs
& $\#$ of merged PRs in the repository
& Numeric
& The number of accepted PRs may indicate established norms for handling new submissions, which could influence acceptance \cite{chen2025predictor}. \\
\cline{2-5}

& acc\_rate
& \% of merged PRs in the repository
& Numeric
& The repository's overall merge rate may reflect its governance style and openness to incoming contributions \cite{zhang2022pull2,dey2020effect}. \\
\cline{2-5}

& num\_rej\_prs
& $\#$ of rejected PRs in the repository
& Numeric
& A large number of previously rejected PRs may reflect recurring mismatches between submitted changes and repository needs, which can influence acceptance \cite{chen2025predictor}. \\
\cline{2-5}

& rej\_rate$^{*}$ 
& \% of rejected PRs in the repository
& Numeric
& The repository's overall rejection rate may indicate strict review practices and governance styles for external contributions. \\
\cline{2-5}

& num\_open\_prs
& $\#$ of open PRs in the repository
& Numeric
& Many concurrent open PRs indicate review congestion, and new PRs may not get the review needed for acceptance \cite{yu2015wait, rabbi2026insights}. \\
\hline

\multirow[c]{15}{*}[-70pt]{%
    \rotatebox[origin=c]{90}{\scriptsize Pull Request (PR)}%
}
& num\_commits\_pr
& $\#$ of initial commits in the PR
& Numeric
& PRs with multiple commits may be more complex and may require additional effort from reviewers \cite{dey2020effect,chen2025predictor,rabbi2026insights}. \\
\cline{2-5}

& num\_file\_changed
& $\#$ of files changed in the PR
& Numeric
& PRs modifying many files may have a broader scope and may require additional effort from reviewers \cite{tsay2014influence,gousios2014exploratory,zhang2022pull2,chen2025predictor, rabbi2026insights}. \\
\cline{2-5}

& additions
& $\#$ of lines added in the PR
& Numeric
& Large additions may increase uncertainty about correctness and suitability for integration \cite{dey2020effect,chen2025predictor,zhang2022pull2,rabbi2026insights}. \\
\cline{2-5}

& deletions
& $\#$ of lines removed in the PR
& Numeric
& Large deletions may simplify maintenance but raise concern if critical functionality is removed \cite{dey2020effect,zhang2022pull2,chen2025predictor,rabbi2026insights}. \\
\cline{2-5}

& has\_test\_files
& Contains test files
& Binary
& It may help reviewers verify the proposed changes, which can influence acceptance \cite{tsay2014influence}. \\
\cline{2-5}

& has\_doc\_files
& Contains documentation files
& Binary
& Documentation changes may explain new or modified behavior and make the contribution easier to understand \cite{chen2025predictor}. \\
\cline{2-5}

& has\_source\_files
& Contains source code files
& Binary
& PRs modifying source files may affect multiple components and increase concerns \cite{chen2025predictor}. \\
\cline{2-5}

& has\_config\_files$^{*}$ 
& Contains configuration files
& Binary
& Configuration changes may alter how the project builds or runs, which may affect acceptance. \\
\cline{2-5}

& has\_dep\_files$^{*}$ 
& Contains dependency files
& Binary
& Dependency changes may introduce incompatible or vulnerable libraries, which may raise concerns about acceptance. \\
\cline{2-5}

& has\_ci\_files$^{*}$ 
& Contains continuous integration files
& Binary
& Changes to continuous integration files may affect automated builds and tests, which may require closer review. \\
\cline{2-5}

& test\_gap\_flag
& Changes source code without test files
& Binary
& Source changes without test changes may raise concerns about whether the changes have been checked properly \cite{kononenko2018studying}. \\
\cline{2-5}

& title\_length
& $\#$ of words in the PR title
& Numeric
& A longer title may provide useful information and help reviewers understand the PR \cite{kononenko2018studying,zhao2019improving}. \\
\cline{2-5}

& body\_length
& $\#$ of words in the PR description
& Numeric
& A detailed description may provide clear context to reviewers about the proposed changes \cite{chen2025predictor}. \\
\cline{2-5}

& has\_desc
& PR has a description or not
& Binary
& PRs without descriptions may increase concerns about the proposed changes \cite{kononenko2018studying}. \\
\cline{2-5}

& has\_issue\_ref
& PR has any issue reference or not
& Binary
& References to existing issues may clarify the need for the changes and may increase merge likelihood \cite{yu2015wait}. \\
\hline


\end{tabularx}
\endgroup
\begin{tablenotes}[flushleft]
\footnotesize
\item[] $^{*}$ new features (which no earlier studies included) introduced in this work
\end{tablenotes}
\end{table*}

\subsection{Data Preprocessing}
We preprocess the handcrafted features to handle missing values and skewed numerical distributions before prediction and regression analyses. For binary features (i.e., \texttt{first\_pr} and \texttt{has\_desc}), we replace missing values with the mode (i.e., the most frequent observed value) of each feature \cite{jonsson2006benchmarking,delfino2026not,li2025within}. For numerical features, we use K-nearest neighbors (KNN) imputation with $k=5$~\cite{huang2017cross,jonsson2006benchmarking,zhang2012nearest}. 

Since KNN relies on distances between observations, features with larger numerical ranges, such as \texttt{num\_prs}, \texttt{additions}, and \texttt{deletions}, may dominate the distance calculation. To address this issue, we apply RobustScaler~\cite{pedregosa2011scikit} before KNN imputation. It centers each feature around its median and scales it by its interquartile range, which reduces the influence of extreme values.

After imputation, we apply the inverse scaling transformation to restore the numerical features to their original values. This is important because \texttt{acc\_rate} and \texttt{rej\_rate} are derived ratio-based features computed directly from the repository's PR history (i.e., \texttt{num\_prs}, \texttt{num\_acc\_prs}, \texttt{num\_rej\_prs}). 

Scaled values no longer represent original counts, so their ratios would not represent the relevant \texttt{acc\_rate} and \texttt{rej\_rate}. Therefore, we compute the \texttt{acc\_rate} and \texttt{rej\_rate} from \texttt{num\_prs}, \texttt{num\_acc\_prs}, \texttt{num\_rej\_prs} rather than using KNN. If a repository has no previously resolved PRs, we set both \texttt{acc\_rate} and \texttt{rej\_rate} to zero.

Finally, we apply a logarithmic transformation to numerical features (i.e., \texttt{additions} and \texttt{deletions}), to reduce the influence of extreme values before predictive and regression modeling~\cite{dey2020effect,benoit2011linear,harrell2015multivariable}. We leave ratio-based features (i.e., \texttt{acc\_rate} and \texttt{rej\_rate}), and binary features, such as \texttt{first\_pr} and \texttt{has\_desc} unchanged since they do not require transformation \cite{zou2019does}.

To prevent information leakage, we apply preprocessing only on the training data and apply the resulting transformations to the test data.

\section{Experiments and Results}\label{sec: experiments}
\subsection{How accurately and reliably can submission-time information predict the acceptance of agent-authored PRs (RQ1)?}

\subsubsection{\textbf{Approach}} \label{sec: approach} To address RQ1, we train and evaluate six machine learning (ML) classifiers: logistic regression (LR)~\cite{cox1958regression}, decision tree (DT)~\cite{loh2011classification}, random forest (RF)~\cite{breiman2001random}, extra trees (ET)~\cite{geurts2006extremely}, extreme gradient boosting (XGB)~\cite{chen2016xgboost}, and Light Gradient-Boosting Machine (LGBM)~\cite{ke2017lightgbm}. These classifiers have been widely used in prior studies~\cite{dey2020effect,jiang2020ctcppre,jiang2021predicting,zhang2022pull,chen2025predictor,pansuriya2026predicting,minh2026early,azeem2024code}. Moreover, we also include a majority-class baseline (MB)~\cite{pedregosa2011scikit}, which classifies every PR as merged, the dominant outcome in our dataset. This helps determine whether the ML classifiers outperform a simple majority-class prediction strategy beyond simply predicting the majority class \cite{he2009learning}.

\begin{table}[htbp]
\centering
\caption{Hyperparameter search space for ML classifiers}
\label{tab:rq1_hyperparameters}
\setlength{\tabcolsep}{2.5pt}
\renewcommand{\arraystretch}{0.95}

\begin{tabular}{|l|l|l|}
\hline
\textbf{Model} & \textbf{Hyperparameter} & \textbf{Values} \\
\hline
\noalign{\vskip 2pt}
\hline
LR & C &
0.01, 0.1, 0.5, 1, \textbf{2}$^{*}$, 10 \\
\hline

\multirow{4}{*}{DT}
& max\_depth &
10, 15, 20, 30, \textbf{None}$^{*}$ \\
& min\_samples\_leaf &
1, 2, \textbf{3}$^{*}$, 5, 10 \\
& min\_samples\_split &
\textbf{2}$^{*}$, 10 \\
& max\_leaf\_nodes &
\textbf{128}$^{*}$, None \\
\hline

\multirow{5}{*}{RF}
& n\_estimators &
300, \textbf{400}$^{*}$, 500, 600, 700 \\
& max\_depth &
15, 25, \textbf{None}$^{*}$ \\
& max\_features &
sqrt, \textbf{0.5}$^{*}$, 0.7 \\
& min\_samples\_leaf &
1, 2, \textbf{3}$^{*}$ \\
& min\_samples\_split &
\textbf{2}$^{*}$, 5 \\
\hline

\multirow{5}{*}{ET}
& n\_estimators &
300, \textbf{400}$^{*}$, 500, 600, 700 \\
& max\_depth &
20, \textbf{None}$^{*}$ \\
& max\_features &
sqrt, \textbf{0.5}$^{*}$, 0.7 \\
& min\_samples\_leaf &
1, 2, \textbf{3}$^{*}$ \\
& min\_samples\_split &
\textbf{2}$^{*}$, 5 \\
\hline

\multirow{9}{*}{XGB}
& n\_estimators &
500, \textbf{600}$^{*}$, 700, 800, 1000, 1100 \\
& learning\_rate &
0.015, 0.02, 0.023, 0.03, \textbf{0.04}$^{*}$, 0.05 \\
& max\_depth &
5, 6, 7, 8, 9, \textbf{10}$^{*}$ \\
& subsample &
0.8, 0.85, 0.9, \textbf{0.95}$^{*}$, 0.992 \\
& colsample\_bytree &
0.7, 0.75, 0.768, 0.8, \textbf{0.9}$^{*}$ \\
& min\_child\_weight &
\textbf{5}$^{*}$, 10, 15, 19, 20 \\
& gamma &
\textbf{0.5}$^{*}$, 1, 1.5, 1.501, 2 \\
& reg\_alpha &
0.005, 0.0054, \textbf{0.01}$^{*}$, 0.05, 0.1 \\
& reg\_lambda &
\textbf{0.5}$^{*}$, 0.6, 0.609, 1, 2 \\
\hline

\multirow{5}{*}{LGBM}
& n\_estimators &
300, 400, 500, 700, \textbf{800}$^{*}$ \\
& learning\_rate &
\textbf{0.02}$^{*}$, 0.03, 0.04, 0.05, 0.07, 0.08 \\
& num\_leaves &
15, 31, \textbf{63}$^{*}$, 127 \\
& max\_depth &
\textbf{10}$^{*}$, None \\
& min\_child\_samples &
\textbf{20}$^{*}$, 30, 40 \\
\hline
\multicolumn{3}{l}{$^{*}$ indicates the selected optimal hyperparameter value.}
\end{tabular}

\end{table}

We evaluate the ML classifiers using repeated stratified 10-fold cross-validation with five repetitions~\cite{kohavi1995study,molinaro2005prediction}. In each repetition, we divide the dataset into ten folds while preserving the proportions of merged and rejected PRs. Each classifier is trained on nine folds and evaluated on the remaining fold. We repeat this procedure with five different random partitions to reduce sensitivity to a single data split and assess performance variability across different splits. This results in 50 evaluations per classifier, from which we report the mean performance.

Moreover, we also perform hyperparameter tuning to select the best-performing configuration for each ML classifier~\cite{pansuriya2026predicting,bischl2023hyperparameter}. Table~\ref{tab:rq1_hyperparameters} presents the candidate hyperparameter values for each ML classifier. We report the prediction performance of each ML classifier using its selected hyperparameter configuration in Section~\ref{sec:rq1results}.

To address class imbalance, we use class-balanced weighting for the six ML classifiers. The weights are determined from the training data, with higher weights assigned to the minority class (rejected PRs). This helps reduce the tendency of classifiers to favor merged PRs~\cite{he2009learning}. We assess prediction performance using accuracy (A)~\cite{fawcett2006introduction}, balanced accuracy (BA)~\cite{brodersen2010balanced}, precision (P), recall (R), F1-score~\cite{sokolova2009systematic}, and the area under the receiver operating characteristic curve (AUC)~\cite{fawcett2006introduction}. 

Beyond these performance metrics, we also evaluate prediction reliability using the Brier score \cite{rufibach2010use} and expected calibration error (ECE) \cite{posocco2021estimating}. The Brier score measures the average squared difference between predicted merge probabilities and actual outcomes~\cite{glenn1950verification}, while ECE measures the gap between predicted probabilities and observed merge rates across ten probability groups~\cite{naeini2015obtaining}. Lower values indicate better performance for both metrics.

To further examine prediction behavior, we follow prior work on confidence-based prediction and define a prediction as high-confidence when its assigned probability is at least 0.80 \cite{geifman2017selective}. We assess these predictions using coverage (\% of PRs have prediction probability $\geq$ 0.80), overall accuracy (A), false merge rate (FMR)~\cite{naidu2023review}, and false reject rate (FRR)~\cite{naidu2023review}. Finally, we compare FMR and FRR across the six coding agents for each classifier to identify which agents PRs are more challenging for the classifiers to predict \cite{sokolova2009systematic}.

\subsubsection{\textbf{Results}} \label{sec:rq1results} We present the RQ1 results across three aspects: overall prediction performance, prediction calibration and reliability, and agent-specific prediction errors.
\par\smallskip
\noindent\textbf{Prediction Performance.} Table~\ref{tab:rq1_performance} presents the prediction performance of the six ML classifiers and the MB. We observe that all ML classifiers except LR and DT outperform MB in predicting merged and rejected PRs. Among the classifiers, RF, ET, and XGB achieve the highest accuracy (A) of 0.81, while ET and XGB lead in AUC (0.85). However, LGBM outperforms other classifiers in terms of balanced accuracy (BA), with a value of 0.76.

\begin{table}[htbp]
\centering
\caption{Prediction results of ML classifiers}
\label{tab:rq1_performance}

\setlength{\tabcolsep}{6pt}
\renewcommand{\arraystretch}{1.1}

\resizebox{\columnwidth}{!}{%
\begin{tabular}{|l|r|r|r|r|r|r|r|r|r|}
\hline
\multirow{2}{*}{\textbf{Model}}
& \multicolumn{3}{c|}{\textbf{Overall Performance}}
& \multicolumn{3}{c|}{\textbf{Merge PRs}}
& \multicolumn{3}{c|}{\textbf{Reject PRs}} \\
\cline{2-10}

& \textbf{A}
& \textbf{BA}
& \textbf{AUC}
& \textbf{P}
& \textbf{R}
& \textbf{F1}
& \textbf{P}
& \textbf{R}
& \textbf{F1} \\
\hline
\noalign{\vskip 2pt}
\hline

MB
& 0.74 & 0.50 & 0.50
& 0.74 & 1.00 & 0.85
& 0.00 & 0.00 & 0.00 \\
\hline

LR
& 0.73 & 0.74 & 0.81
& \textbf{0.89} & 0.73 & 0.80
& 0.49 & \textbf{0.74} & 0.59 \\
\hline

DT
& 0.71 & 0.72 & 0.80
& 0.88 & 0.71 & 0.78
& 0.47 & 0.73 & 0.57 \\
\hline

RF
& \textbf{0.81} & 0.71 & 0.84
& 0.83 & \textbf{0.93} & \textbf{0.88}
& \textbf{0.70} & 0.48 & 0.57 \\
\hline

ET
& \textbf{0.81} & 0.73 & \textbf{0.85}
& 0.85 & 0.91 & \textbf{0.88}
& 0.69 & 0.54 & 0.60 \\
\hline

XGB
& \textbf{0.81} & 0.74 & \textbf{0.85}
& 0.86 & 0.88 & 0.87
& 0.64 & 0.61 & \textbf{0.63} \\
\hline

LGBM
& 0.78 & \textbf{0.76} & 0.84
& 0.88 & 0.81 & 0.84
& 0.56 & 0.71 & \textbf{0.63} \\
\hline

\end{tabular}%
}
\end{table}

A closer examination of the class-specific results reveals differences in the prediction of merged and rejected PRs. RF achieves the highest recall (R) of 0.93 and F1-score of 0.88 for merged PRs, whereas LR leads in recall for rejected PRs (0.74). However, XGB and LGBM perform best in terms of F1-score for rejected PRs (0.63). Notably, the F1-scores for rejected PRs remain lower than those for merged PRs across all classifiers. This suggests that rejected PRs are more difficult to identify correctly, despite relatively high overall prediction performance.

\par\smallskip
\noindent\textbf{Prediction Calibration and Reliability.} Table~\ref{tab:rq1_confidence} presents the prediction calibration and reliability results of the six ML classifiers. We find that ET has the lowest Brier score (0.13), while RF and ET record the lowest ECE (0.04). This indicates that both classifiers produce more reliable probability estimates than the others.

\begin{table}[htbp]
\centering
\caption{Prediction calibration and reliability}
\label{tab:rq1_confidence}
\setlength{\tabcolsep}{3pt}
\renewcommand{\arraystretch}{1.1}
\begin{threeparttable}
\begin{tabular}{|l|r|r|r|r|r|r|r|}
\hline
\makecell[tl]{\textbf{Model}}
& \makecell[tc]{\textbf{Brier}\\$\downarrow$}
& \makecell[tc]{\textbf{ECE}\\$\downarrow$}
& \makecell[tc]{\textbf{Coverage}\\\textbf{(\%)}}
& \makecell[tc]{\textbf{A}\\\textbf{(\%)}}
& \makecell[tc]{\textbf{BA}\\\textbf{(\%)}}
& \makecell[tc]{\textbf{FMR}\\\textbf{(\%)}}
& \makecell[tc]{\textbf{FRR}\\\textbf{(\%)}} \\
\hline
\noalign{\vskip 2pt}
\hline

LR
& 0.18 & 0.17 & 36.18 & 87.98 & 88.49 & 10.45 & 12.57 \\
\hline

DT
& 0.18 & 0.16 & 39.03 & 85.84 & 86.97 & 10.68 & 15.39 \\
\hline

RF
& 0.14 & \textbf{0.04}
& 43.69 & 94.08 & 78.18 & 42.76 & 0.88 \\
\hline

ET
& \textbf{0.13} & \textbf{0.04}
& 45.21 & \textbf{94.17} & 81.89 & 35.10 & 1.13 \\
\hline

XGB
& 0.14 & 0.05
& \textbf{59.48} & 90.99 & 83.22 & 29.75 & 3.81 \\
\hline

LGBM
& 0.15 & 0.12
& 42.28 & 92.43 & \textbf{90.52} & 12.96 & 6.00 \\
\hline

\end{tabular}
\end{threeparttable}
\end{table} 

To further examine prediction reliability, we analyze predictions with confidence scores of at least 0.80. XGB achieves the highest coverage (59.48\%), meaning that more than half of its predictions have confidence scores of at least 0.80. Among these high-confidence predictions, ET achieves the highest accuracy (A) of 94.17\%. However, ET misclassifies 35.10\% of rejected PRs as merged, despite its low calibration errors and higher accuracy (A). RF also shows a similar pattern, with a FMR of 42.76\%. In contrast, LGBM delivers the highest balanced accuracy (BA) of 90.52\% and a considerably lower FMR (12.96\%). These findings indicate that low calibration errors do not necessarily ensure reliable prediction of both merged and rejected PRs.

\par
\begin{figure}[htbp]
    \centering
    \includegraphics[scale=0.32]{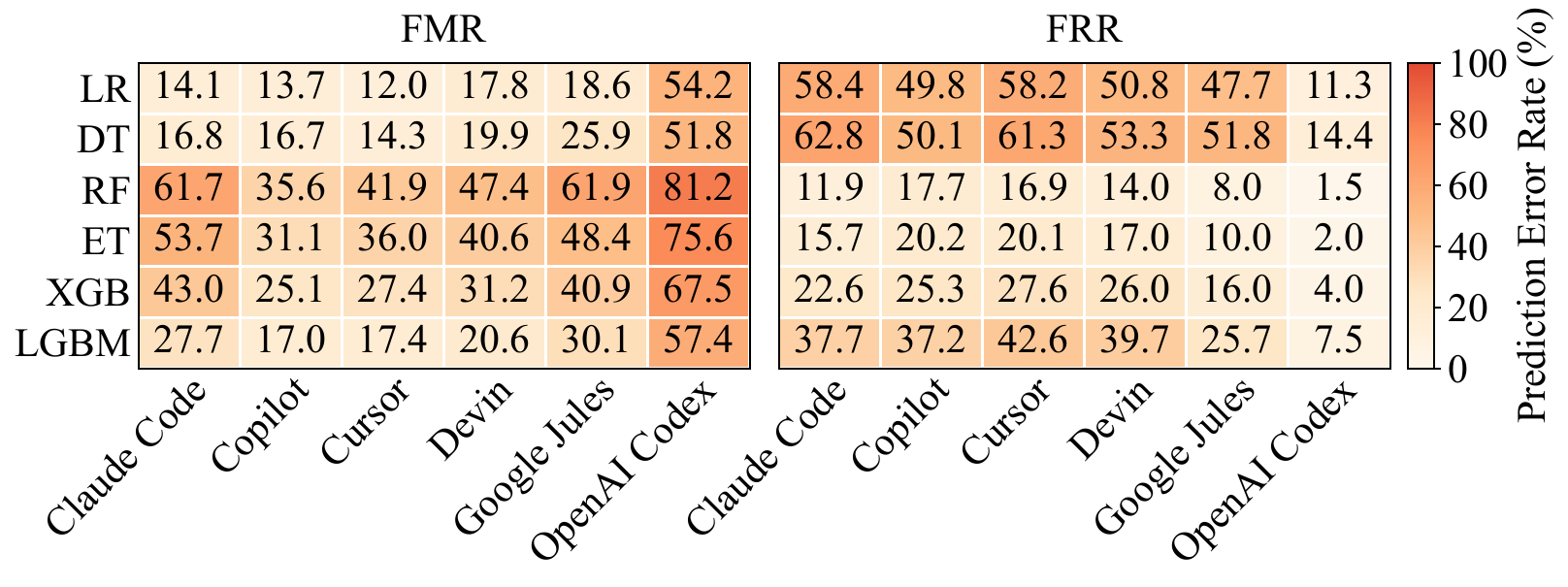}
    \caption{Agent-wise false merge and false reject rates}
    \label{fig:rq1_agent_errors}
\end{figure}

\smallskip
\noindent\textbf{Agent-specific Prediction Errors.} To examine how prediction errors vary across coding agents, we compare the FMR and FRR of the six ML classifiers for PRs authored by each agent, as shown in Fig.~\ref{fig:rq1_agent_errors}. We observe that all classifiers have the highest FMR for PRs authored by OpenAI Codex, ranging from 51.8\% for DT to 81.2\% for RF. In contrast, the FRR for these PRs remains the lowest across all classifiers, ranging from 1.5\% for RF to 14.4\% for DT.

A closer examination reveals that both RF and ET have higher FMR and lower FRR than the other classifiers. For instance, RF misclassifies 81.2\% of rejected OpenAI Codex PRs as merged, while incorrectly rejecting only 1.5\% of merged PRs from the same agent. LR and DT show the opposite pattern for PRs from most other agents, with relatively lower FMR but higher FRR. These findings suggest that the classifiers exhibit different prediction error patterns across coding agents, with rejected PRs from OpenAI Codex being particularly difficult to predict correctly.

Based on the above analyses, we derive the answer to RQ1 as follows:
\newtcolorbox{rq1answer}{
    colback=gray!10,
    colframe=black!100,
    boxrule=0.5pt,
    arc=0pt,
    width=\columnwidth,
    left=0pt,
    right=0pt,
    top=0pt,
    bottom=0pt
}
\begin{rq1answer}
\textbf{Answer to RQ1:} Submission-time information helps predict the outcomes of agent-authored PRs, although rejected PRs remain more difficult to identify. Even models with low calibration errors frequently misclassify rejected PRs as merged, particularly those authored by OpenAI Codex. Thus, early-stage predictions can support PR assessment but should not replace peer review.
\end{rq1answer}

\subsection{How well do the prediction models generalize across repositories, coding agents, and later PRs (RQ2)?}
\subsubsection{\textbf{Approach}}
To address RQ2, we analyze how well the prediction models generalize to PRs from unseen repositories, unseen coding agents, and later periods and follow the similar evaluation strategy described in Section~\ref{sec: approach}. For cross-repository evaluation, we ensure that PRs from the same repository do not appear in both the training and test sets. For cross-agent evaluation, we apply leave-one-agent-out~\cite{wong2015performance} and in each step, we train the models on PRs from five coding agents and evaluate them on PRs from the remaining agent. This process is repeated for all six coding agents.

For PRs from later periods, we divide the dataset into five chronological splits using an expanding-window strategy. The initial training set contains approximately the earliest 50\% of PRs, followed by the next 10\% for testing. In each subsequent split, the training set expands by approximately 10\%, and the next 10\% is used for testing. Thus, all training PRs precede the corresponding test PRs chronologically.

\subsubsection{\textbf{Results}} Table~\ref{tab:rq2_generalization} presents the prediction performance of the models across three generalization settings. Relative to RQ1, we find that the highest AUC drops from 0.85 to 0.78 for unseen repositories, 0.69 for unseen coding agents, and 0.83 for later PRs. A similar pattern appears in balanced accuracy (BA), which decreases from 0.76 to 0.70, 0.62, and 0.74, respectively. The largest decline occurs for unseen coding agents, followed by unseen repositories, while performance on later PRs remains close to the overall evaluation in Table~\ref{tab:rq1_performance}.

\begin{table}[htbp]
\centering
\caption{Prediction performance across three generalization settings}
\label{tab:rq2_generalization}
\setlength{\tabcolsep}{6pt}
\renewcommand{\arraystretch}{1.15}
\resizebox{\columnwidth}{!}{%
\begin{tabular}{|c|l|r|r|r|r|r|r|r|r|r|}
\hline
\multirow{2}{*}{\textbf{Setting}}
& \multirow{2}{*}{\textbf{Model}}
& \multicolumn{3}{c|}{\textbf{Overall Performance}}
& \multicolumn{3}{c|}{\textbf{Merge PRs}}
& \multicolumn{3}{c|}{\textbf{Reject PRs}} \\
\cline{3-11}
& & \textbf{A} & \textbf{BA} & \textbf{AUC}
& \textbf{P} & \textbf{R} & \textbf{F1}
& \textbf{P} & \textbf{R} & \textbf{F1} \\

\hline
\noalign{\vskip 2pt}
\hline

\multirow{6}{*}{\rotatebox[origin=c]{90}{\textbf{Unseen Repositories}}}
& LR   & 0.69 & \textbf{0.70} & \textbf{0.78}
& \textbf{0.87} & 0.64 & 0.73
& 0.49 & \textbf{0.76} & \textbf{0.59} \\
\cline{2-11}
& DT   & 0.62 & 0.64 & 0.71
& 0.83 & 0.56 & 0.66
& 0.42 & 0.73 & 0.53 \\
\cline{2-11}
& RF   & \textbf{0.76} & 0.65 & 0.76
& 0.78 & \textbf{0.90} & \textbf{0.84}
& \textbf{0.65} & 0.41 & 0.50 \\
\cline{2-11}
& ET   & \textbf{0.76} & 0.67 & 0.77
& 0.79 & 0.89 & \textbf{0.84}
& 0.64 & 0.45 & 0.53 \\
\cline{2-11}
& XGB  & 0.74 & \textbf{0.70} & \textbf{0.78}
& 0.82 & 0.81 & 0.81
& 0.57 & 0.59 & 0.58 \\
\cline{2-11}
& LGBM & 0.70 & \textbf{0.70} & \textbf{0.78}
& 0.85 & 0.69 & 0.76
& 0.51 & 0.72 & \textbf{0.59} \\
\hline

\multirow{6}{*}{\rotatebox[origin=c]{90}{\textbf{Unseen Agents}}}
& LR   & 0.62 & \textbf{0.62} & \textbf{0.69}
& \textbf{0.80} & 0.58 & 0.65
& 0.46 & 0.66 & \textbf{0.51} \\
\cline{2-11}
& DT   & 0.57 & 0.58 & 0.62
& 0.78 & 0.47 & 0.56
& 0.40 & \textbf{0.70} & 0.49 \\
\cline{2-11}
& RF   & 0.67 & 0.54 & 0.65
& 0.70 & \textbf{0.93} & \textbf{0.79}
& 0.51 & 0.16 & 0.21 \\
\cline{2-11}
& ET   & \textbf{0.68} & 0.56 & 0.67
& 0.71 & 0.90 & \textbf{0.79}
& \textbf{0.56} & 0.23 & 0.28 \\
\cline{2-11}
& XGB  & 0.66 & 0.59 & 0.66
& 0.75 & 0.77 & 0.75
& 0.45 & 0.42 & 0.41 \\
\cline{2-11}
& LGBM & 0.63 & 0.60 & 0.67
& 0.79 & 0.61 & 0.65
& 0.44 & 0.59 & 0.47 \\
\hline

\multirow{6}{*}{\rotatebox[origin=c]{90}{\textbf{Later PRs}}}
& LR   & 0.68 & 0.73 & 0.81
& \textbf{0.91} & 0.61 & 0.73
& 0.46 & \textbf{0.85} & 0.59 \\
\cline{2-11}
& DT   & 0.64 & 0.69 & 0.77
& 0.88 & 0.57 & 0.69
& 0.42 & 0.80 & 0.55 \\
\cline{2-11}
& RF   & 0.78 & 0.70 & 0.81
& 0.83 & \textbf{0.88} & \textbf{0.85}
& \textbf{0.62} & 0.52 & 0.57 \\
\cline{2-11}
& ET   & \textbf{0.79} & 0.73 & 0.82
& 0.85 & 0.86 & \textbf{0.85}
& \textbf{0.62} & 0.60 & 0.61 \\
\cline{2-11}
& XGB  & 0.77 & \textbf{0.74} & \textbf{0.83}
& 0.87 & 0.80 & 0.84
& 0.57 & 0.68 & \textbf{0.62} \\
\cline{2-11}
& LGBM & 0.73 & \textbf{0.74} & \textbf{0.83}
& 0.90 & 0.70 & 0.79
& 0.51 & 0.78 & 0.61 \\
\hline

\end{tabular}%
}
\end{table}

For unseen repositories, we find that both RF and ET obtain the highest accuracy (A) of 0.76, compared to 0.81 in Table~\ref{tab:rq1_performance}. For unseen coding agents, we observe that ET achieves the highest accuracy (A) of 0.68, while LR achieves the highest BA of 0.62 and AUC of 0.69. Notably, RF achieves a recall (R) of 0.93 for merged PRs but only 0.16 for rejected PRs. In contrast, LR achieves a recall of 0.58 for merged PRs and 0.66 for rejected PRs. This explains why LR achieves a higher BA than ET (0.62 vs. 0.56), despite its lower accuracy (A). For PRs from later periods, ET achieves an accuracy (A) of 0.79, while XGB and LGBM achieve the highest AUC of 0.83. We find that these results remain closer to those in Table~\ref{tab:rq1_performance} than the results for unseen repositories and coding agents.

The class-specific results show that rejected PRs are more difficult to identify. For unseen coding agents, RF maintains its recall (R) of 0.93 for merged PRs but drops from 0.48 to 0.16 for rejected PRs. We observe a similar pattern for ET, with rejected PR recall decreasing from 0.54 to 0.23. Their F1-scores for rejected PRs also decline from 0.57 to 0.21 for RF and from 0.60 to 0.28 for ET. 

Overall, we observe that the models face greater challenges with unseen coding agents, especially when identifying rejected PRs. This may be because PR characteristics differ across coding agents, which makes it harder for the models to recognize patterns learned from other agents PRs.
Based on the above analyses, we derive the answer to RQ2 as follows:

\newtcolorbox{rq2answer}{
    colback=gray!10,
    colframe=black!100,
    boxrule=0.5pt,
    arc=0pt,
    width=\columnwidth,
    left=0pt,
    right=0pt,
    top=0pt,
    bottom=0pt
}
\begin{rq2answer}
\textbf{Answer to RQ2:} Prediction models show relatively small performance declines on later PRs and moderate declines on PRs from unseen repositories. However, their performance declines substantially on PRs from unseen coding agents, where rejected PRs are particularly difficult to predict correctly.
\end{rq2answer}

\subsection{How much does each feature profile contribute to predicting the outcomes of agent-authored PRs (RQ3)?}

\subsubsection{\textbf{Approach}}
To address RQ3, we examine the contributions of four feature profiles through two different analyses. First, we evaluate each feature profile independently to determine how well it predicts PR outcomes on its own. Next, we remove one feature profile at a time from the complete feature set to measure how much its removal affects prediction performance. We utilize LGBM model based on its overall predictive performance and use the same evaluation strategy described in section~\ref{sec: approach}.

To assess the statistical significance of performance differences in both analyses, we use the Nadeau-Bengio corrected paired t-test~\cite{nadeau1999inference}. We select this test because repeated cross-validation uses overlapping training sets, which makes the performance estimates dependent. For each comparison, we calculate the performance difference between two feature configurations on the same test fold. Repeated stratified 10-fold cross-validation with five repetitions provides 50 paired differences for each metric. We report their mean $\Delta$ and use the corrected paired t-test to assess its statistical significance. Since we perform multiple comparisons, we further apply Holm's correction~\cite{holm1979simple} to control the family-wise risk of false positives across multiple comparisons.

To complement the significance tests, we estimate 95\% confidence intervals (CIs) using 2,000 repository-clustered bootstrap samples~\cite{cameron2008bootstrap,efron1986bootstrap}. While the significance tests assess whether performance differences are statistically significant, the bootstrap CIs help quantify uncertainty in the magnitude of these differences. This allows us to examine how sensitive the observed differences are to the repositories included in the evaluation. We use repository-level resampling because PRs from the same repository may share review practices and acceptance patterns. 

For each sample, we select repositories with replacement and include all their PRs. We then calculate performance differences using saved out-of-fold predictions without retraining the models. For each repetition, we calculate the metrics from the selected PRs and obtain the difference between the two configurations. We average these differences across five repetitions and use the 2.5th and 97.5th percentiles to construct the 95\% CIs. Following prior studies, we use 2,000 bootstrap samples to obtain reasonably stable confidence interval estimates ~\cite{wood2004statistical,wagstaff2009using}.

\subsubsection{\textbf{Results}}
We present the findings of RQ3 in two parts: standalone feature profile evaluation and ablation analysis.
\par\smallskip
\noindent\textbf{Performance of Individual Feature Profiles.} Table~\ref{tab:profiles_standalone} presents the prediction performance of each feature profile when used separately. We find that the repository profile (R) delivers the highest performance in four of the five metrics, with an accuracy (A) of 0.706, balanced accuracy (BA) of 0.723, and AUC of 0.802. It also achieves the highest F1-score for rejected PRs (0.576), while the semantic (S) profile achieves the highest F1-score for merged PRs (0.780). This may be because a repository's contribution and acceptance history provides useful information about the types of PRs that are likely to be merged or rejected.

\begin{table}[htbp]
\centering
\caption{Prediction performance using each feature profile separately}
\label{tab:profiles_standalone}
\setlength{\tabcolsep}{3.5pt}
\renewcommand{\arraystretch}{0.9}
\begin{threeparttable}
\begin{adjustbox}{max width=\columnwidth}
\begin{tabular}{|l|l|r|r|r|r|}
\hline
\textbf{Metric} & \textbf{Profile} & \textbf{Value} & $\boldsymbol{\Delta}$ & \textbf{[95\% CI]} & $\boldsymbol{p_{\mathrm{adj}}}$ \\
\hline
\noalign{\vskip 2pt}
\hline
\multirow{4}{*}{\textbf{A}}
& R & \textbf{0.706} & -- & -- & -- \\
\cline{2-6}
& C & 0.696 & -0.011 & [-0.021, -0.001] & $<0.001^{***}$ \\
\cline{2-6}
& PR & 0.676 & -0.030 & [-0.053, -0.014] & $<0.001^{***}$ \\
\cline{2-6}
& S & 0.702 & -0.004 & [-0.019, +0.010] & $0.149$ \\
\hline

\multirow{4}{*}{\textbf{BA}}
& R & \textbf{0.723} & -- & -- & -- \\
\cline{2-6}
& C & 0.714 & -0.009 & [-0.0171, +0.0003] & $<0.001^{***}$ \\
\cline{2-6}
& PR & 0.672 & -0.051 & [-0.064, -0.039] & $<0.001^{***}$ \\
\cline{2-6}
& S & 0.690 & -0.033 & [-0.041, -0.022] & $<0.001^{***}$ \\
\hline

\multirow{4}{*}{\textbf{AUC}}
& R & \textbf{0.802} & -- & -- & -- \\
\cline{2-6}
& C & 0.787 & -0.015 & [-0.030, -0.001] & $<0.001^{***}$ \\
\cline{2-6}
& PR & 0.736 & -0.066 & [-0.087, -0.051] & $<0.001^{***}$ \\
\cline{2-6}
& S & 0.763 & -0.039 & [-0.055, -0.029] & $<0.001^{***}$ \\
\hline

\multirow{4}{*}{\textbf{F1 Merge}}
& R & 0.775 & -- & -- & -- \\
\cline{2-6}
& C & 0.766 & -0.009 & [-0.023, +0.002] & $<0.001^{***}$ \\
\cline{2-6}
& PR & 0.756 & -0.020 & [-0.047, +0.002] & $<0.001^{***}$ \\
\cline{2-6}
& S & \textbf{0.780} & +0.005 & [-0.010, +0.028] & $0.020^{*}$ \\
\hline

\multirow{4}{*}{\textbf{F1 Reject}}
& R & \textbf{0.576} & -- & -- & -- \\
\cline{2-6}
& C & 0.565 & -0.010 & [-0.017, -0.003] & $<0.001^{***}$ \\
\cline{2-6}
& PR & 0.518 & -0.057 & [-0.071, -0.045] & $<0.001^{***}$ \\
\cline{2-6}
& S & 0.540 & -0.036 & [-0.045, -0.026] & $<0.001^{***}$ \\
\hline

\end{tabular}
\end{adjustbox}
\begin{tablenotes}[flushleft]
\footnotesize
\item[] Here, $\Delta$ denotes the difference relative to R. The 95\% CIs are repository-clustered bootstrap intervals. Significance codes: $^{*}p_{\mathrm{adj}}<0.05$, $^{**}p_{\mathrm{adj}}<0.01$, $^{***}p_{\mathrm{adj}}<0.001$.
\end{tablenotes}
\end{threeparttable}
\end{table}

Among the remaining profiles, the semantic (S) profile achieves the second-highest accuracy (A) of 0.702 and the highest F1-score for merged PRs (0.780). However, the contributor (C) profile performs better in balanced accuracy (0.714), AUC (0.787), and F1-score for rejected PRs (0.565). The PR-level profile shows the lowest performance across all five metrics. These indicate that repository (R) and contributor (C) history provide stronger predictive signals for balanced accuracy, AUC, and the identification of rejected PRs, while semantic (S) features are particularly useful for merged PRs.

Since the repository profile (R) provides the highest standalone balanced accuracy, we use it as the reference for comparison. We find that all performance differences are statistically significant after Holm correction ($p_{\mathrm{adj}}<0.05$), except for accuracy (A) between the semantic (S) and repository (R) profiles ($p_{\mathrm{adj}}=0.149$). The 95\% bootstrap CI [$-0.019$, $+0.010$] also includes zero, which suggests that the difference remains uncertain. Similarly, the 95\% bootstrap CIs include zero for BA and the merged-PR F1-score in the contributor (C) profile, the merged-PR F1-score in the PR-level (P) profile, and the accuracy (A) and merged-PR F1-score in the semantic (S) profile. Notably, although the semantic (S) profile achieves a significantly higher F1-score for merged PRs ($\Delta=+0.005$, $p_{\mathrm{adj}}=0.020$), its 95\% bootstrap CI [$-0.010$, $+0.028$] includes zero. This suggests that the observed improvement is not robust under repository-level bootstrap resampling.

\par\smallskip
\noindent\textbf{Ablation Study.} To assess the contribution of each feature profile in prediction, we remove one profile at a time from the LGBM model and compare its performance with that of the model using all feature profiles, as shown in Table~\ref{tab:profiles_ablation}. We find that removing the PR-level profile causes the largest decline in all five metrics. Accuracy (A) decreases from 0.779 to 0.755, while AUC drops from 0.844 to 0.825. The F1-scores for merged and rejected PRs also decrease by 0.020 and 0.024, respectively. This suggests that PR-level features provide useful information when combined with other profiles.

\begin{table}[htbp]
\centering
\caption{Prediction performance after removing each feature profile}
\label{tab:profiles_ablation}
\setlength{\tabcolsep}{3.5pt}
\renewcommand{\arraystretch}{0.9}
\begin{threeparttable}
\begin{adjustbox}{max width=\columnwidth}
\begin{tabular}{|l|l|r|r|r|r|}
\hline
\textbf{Metric} & \textbf{Profile} & \textbf{Value} & $\boldsymbol{\Delta}$ & \textbf{[95\% CI]} & $\boldsymbol{p_{\mathrm{adj}}}$ \\
\hline
\noalign{\vskip 2pt}
\hline
\multirow{5}{*}{\textbf{A}}
& All & \textbf{0.779} & -- & -- & -- \\
\cline{2-6}
& -C & 0.766 & -0.013 & [-0.020, -0.008] & $<0.001^{***}$ \\
\cline{2-6}
& -R & 0.767 & -0.012 & [-0.017, -0.007] & $<0.001^{***}$ \\
\cline{2-6}
& -PR & 0.755 & \textbf{-0.024} & [-0.035, -0.016] & $<0.001^{***}$ \\
\cline{2-6}
& -S & 0.763 & -0.016 & [-0.023, -0.012] & $<0.001^{***}$ \\
\hline

\multirow{5}{*}{\textbf{BA}}
& All & \textbf{0.756} & -- & -- & -- \\
\cline{2-6}
& -C & 0.744 & -0.012 & [-0.016, -0.009] & $<0.001^{***}$ \\
\cline{2-6}
& -R & 0.744 & -0.011 & [-0.016, -0.007] & $<0.001^{***}$ \\
\cline{2-6}
& -PR & 0.740 & \textbf{-0.016} & [-0.026, -0.010] & $<0.001^{***}$ \\
\cline{2-6}
& -S & 0.754 & -0.002 & [-0.010, +0.005] & $0.381$ \\
\hline

\multirow{5}{*}{\textbf{AUC}}
& All & \textbf{0.844} & -- & -- & -- \\
\cline{2-6}
& -C & 0.831 & -0.013 & [-0.018, -0.011] & $<0.001^{***}$ \\
\cline{2-6}
& -R & 0.831 & -0.014 & [-0.020, -0.009] & $<0.001^{***}$ \\
\cline{2-6}
& -PR & 0.825 & \textbf{-0.019} & [-0.029, -0.013] & $<0.001^{***}$ \\
\cline{2-6}
& -S & 0.840 & -0.005 & [-0.009, -0.001] & $<0.001^{***}$ \\
\hline

\multirow{5}{*}{\textbf{F1 Merge}}
& All & \textbf{0.843} & -- & -- & -- \\
\cline{2-6}
& -C & 0.833 & -0.010 & [-0.019, -0.005] & $<0.001^{***}$ \\
\cline{2-6}
& -R & 0.834 & -0.009 & [-0.016, -0.005] & $<0.001^{***}$ \\
\cline{2-6}
& -PR & 0.823 & \textbf{-0.020} & [-0.037, -0.011] & $<0.001^{***}$ \\
\cline{2-6}
& -S & 0.828 & -0.015 & [-0.027, -0.010] & $<0.001^{***}$ \\
\hline

\multirow{5}{*}{\textbf{F1 Reject}}
& All & \textbf{0.627} & -- & -- & -- \\
\cline{2-6}
& -C & 0.611 & -0.016 & [-0.020, -0.013] & $<0.001^{***}$ \\
\cline{2-6}
& -R & 0.612 & -0.016 & [-0.019, -0.012] & $<0.001^{***}$ \\
\cline{2-6}
& -PR & 0.603 & \textbf{-0.024} & [-0.029, -0.019] & $<0.001^{***}$ \\
\cline{2-6}
& -S & 0.620 & -0.007 & [-0.011, -0.003] & $0.019^{*}$ \\
\hline

\end{tabular}
\end{adjustbox}
\begin{tablenotes}[flushleft]
\footnotesize
\item[] Here, $\Delta$ denotes the difference relative to All. The 95\% CIs are repository-clustered bootstrap intervals. Significance codes: $^{*}p_{\mathrm{adj}}<0.05$, $^{**}p_{\mathrm{adj}}<0.01$, $^{***}p_{\mathrm{adj}}<0.001$.
\end{tablenotes}
\end{threeparttable}
\end{table}

We also observe that removing the repository profile (R) reduces balanced accuracy (BA) by 0.011 and the F1-score for rejected PRs by 0.016. The decline in the rejected PR F1-score is larger than that for merged PRs (0.009). This indicates that repository-level (R) features are particularly useful for identifying rejected PRs. Interestingly, the contributor (C) profile has a similar effect, with performance reductions of 0.012 in BA and 0.016 in the F1-score for rejected PRs.

We find that all performance reductions are statistically significant ($p_{\mathrm{adj}}<0.05$), except for BA after the removal of the semantic (S) profile ($p_{\mathrm{adj}}=0.381$). The 95\% bootstrap CIs further support these findings. All intervals exclude zero except for BA after the removal of the semantic (S) profile. These results provide consistent evidence of performance reductions under repository-level bootstrap resampling, except for the effect of semantic features on BA, which remains uncertain.

Based on the above analyses, we now derive the answer to RQ3 as follows:
\newtcolorbox{rq3answer}{
    colback=gray!10,
    colframe=black!100,
    boxrule=0.5pt,
    arc=0pt,
    width=\columnwidth,
    left=0pt,
    right=0pt,
    top=0pt,
    bottom=0pt
}
\begin{rq3answer}
\textbf{Answer to RQ3:} Repository features provide the strongest standalone predictive performance for most metrics, while semantic features achieve the highest standalone F1-score for merged PRs. PR-level features contribute most to overall performance when combined with other profiles. These findings highlight the importance of combining feature profiles rather than relying on a single profile.
\end{rq3answer}

\subsection{Which factors are associated with the acceptance of agent-authored PRs (RQ4)?}

\subsubsection{\textbf{Approach}}
To address RQ4, we use mixed-effects logistic regression (LR) to identify factors associated with the acceptance of agent-authored PRs~\cite{hedeker2003mixed}. We consider 29 handcrafted features and exclude deep semantic features because their embedding dimensions are difficult to interpret individually. Since our goal is to examine associations rather than evaluate prediction performance, we fit the regression model using the full dataset. We apply AutoSpearman~\cite{jiarpakdee2018autospearman} to reduce multicollinearity, which can affect the interpretation of regression coefficients. We use an absolute Spearman correlation threshold of 0.70 and a variance inflation factor (VIF) threshold of 5~\cite{okoye2024correlation}. AutoSpearman removes highly correlated features and retains 20 predictors for the regression analysis.

Since PRs from the same repository may share similar review practices and acceptance patterns, we include a repository-level random intercept in the mixed-effects LR model~\cite{hedeker2003mixed}. This accounts for differences in baseline merge likelihood across repositories and potential dependence among their PRs. We examine the direction and strength of each association using regression estimates, odds ratios (ORs), and 95\% Wald confidence intervals (CIs)~\cite{hosmer2000applied}. We use the Wald test to assess whether each factor has a statistically significant association with PR acceptance, accounting for uncertainty due to random sampling variation. We calculate two-sided Wald p-values to test whether each regression coefficient differs significantly from zero, indicating either a positive or negative association with PR acceptance. We then apply the Benjamini-Hochberg correction~\cite{benjamini1995controlling} across the 20 predictors to control the false discovery rate. Finally, we report conditional $R^2$ to assess the explanatory power of the fixed and repository-specific random effects~\cite{nakagawa2013general}.

\subsubsection{\textbf{Results}}

Table~\ref{tab:mixed_effects_logistic_regression} presents the mixed-effects LR results for agent-authored PR acceptance. The model achieves a conditional $R^2$ of 0.4017, which suggests moderate explanatory power. This indicates that the fixed effects and repository-specific random effects together explain approximately 40.17\% of the variation in PR acceptance.

\begin{table}[htbp]
\centering
\caption{Mixed-Effects Logistic Regression Results for PR Acceptance}
\label{tab:mixed_effects_logistic_regression}
\setlength{\tabcolsep}{2pt}
\renewcommand{\arraystretch}{0.95}

\begin{threeparttable}
\begin{adjustbox}{max width=\columnwidth}
\begin{tabular}{|c|l|r|r|r|r|}
\hline
\textbf{Profile} &
\textbf{Factor} &
\textbf{Estimate} &
\textbf{OR} &
\textbf{[95\% CI]} &
$\boldsymbol{p_{\mathrm{adj}}}$ \\
\hline
\noalign{\vskip 2pt}
\hline

\multirow{2}{*}{\textbf{C}}
& \textbf{num\_rej\_prs\_repo}
& 0.159 & 1.173 & [1.145, 1.202]
& $<0.001^{***}$ \\ \cline{2-6}

& \textbf{first\_pr}
& -0.414 & 0.661 & [0.614, 0.712]
& $<0.001^{***}$ \\ \hline

\multirow{5}{*}{\textbf{R}}
& \textbf{repo\_age}
& 0.074 & 1.077 & [1.040, 1.116]
& $<0.001^{***}$ \\ \cline{2-6}

& num\_stars
& -0.030 & 0.970 & [0.937, 1.004]
& 0.103 \\ \cline{2-6}

& \textbf{num\_rej\_prs}
& -0.262 & 0.770 & [0.745, 0.795]
& $<0.001^{***}$ \\ \cline{2-6}

& num\_open\_prs
& -0.005 & 0.995 & [0.955, 1.037]
& 0.863 \\ \cline{2-6}

& \textbf{rej\_rate}
& -2.448 & 0.087 & [0.063, 0.118]
& $<0.001^{***}$ \\ \hline

\multirow{13}{*}{\textbf{PR}}
& \textbf{num\_commits\_pr}
& 0.185 & 1.203 & [1.119, 1.294]
& $<0.001^{***}$ \\ \cline{2-6}

& \textbf{additions}
& -0.038 & 0.962 & [0.947, 0.978]
& $<0.001^{***}$ \\ \cline{2-6}

& deletions
& 0.004 & 1.004 & [0.989, 1.019]
& 0.701 \\ \cline{2-6}

& has\_test\_files
& 0.030 & 1.030 & [0.962, 1.104]
& 0.465 \\ \cline{2-6}

& \textbf{has\_doc\_files}
& 0.237 & 1.268 & [1.188, 1.353]
& $<0.001^{***}$ \\ \cline{2-6}

& has\_source\_files
& -0.001 & 0.999 & [0.938, 1.063]
& 0.969 \\ \cline{2-6}

& \textbf{has\_config\_files}
& -0.182 & 0.834 & [0.757, 0.918]
& $<0.001^{***}$ \\ \cline{2-6}

& \textbf{has\_dep\_files}
& -0.429 & 0.651 & [0.592, 0.715]
& $<0.001^{***}$ \\ \cline{2-6}

& has\_ci\_files
& 0.134 & 1.143 & [0.994, 1.314]
& 0.081 \\ \cline{2-6}

& \textbf{title\_length}
& -0.098 & 0.906 & [0.838, 0.980]
& $0.020^{*}$ \\ \cline{2-6}

& \textbf{body\_length}
& -0.299 & 0.741 & [0.719, 0.764]
& $<0.001^{***}$ \\ \cline{2-6}

& \textbf{has\_desc}
& 2.090 & 8.082 & [6.213, 10.512]
& $<0.001^{***}$ \\ \cline{2-6}

& \textbf{has\_issue\_ref}
& 1.429 & 4.176 & [3.877, 4.498]
& $<0.001^{***}$ \\ \hline

\end{tabular}
\end{adjustbox}

\begin{tablenotes}[flushleft]
\footnotesize
\item[] Here, significance codes:
$^{*}p_{\mathrm{adj}}<0.05$,
$^{**}p_{\mathrm{adj}}<0.01$,
$^{***}p_{\mathrm{adj}}<0.001$.
\end{tablenotes}

\end{threeparttable}
\end{table}

Contributor (C) history has a strong influence on the likelihood of acceptance of agent-authored PRs. Interestingly, we find that contributors with more previously rejected PRs in the same repository have higher odds of acceptance (OR = 1.173, 95\% CI [1.145, 1.202], $p_{\mathrm{adj}}<0.001$). This indicates that previous rejections do not necessarily reduce the chances of future acceptance. Contributors may become more familiar with the repository's requirements. In contrast, first-time contributors have lower odds of acceptance (OR = 0.661, 95\% CI [0.614, 0.712], $p_{\mathrm{adj}}<0.001$), possibly because they are less familiar with the project's expectations. These findings suggest that prior experience within a repository may be important for PR acceptance, even when that experience includes previous rejections.

Repository (R) characteristics are also associated with the acceptance of agent-authored PRs. We find that repositories with higher historical rejection rates (OR = 0.087, 95\% CI [0.063, 0.118], $p_{\mathrm{adj}}<0.001$) and more previously rejected PRs (OR = 0.770, 95\% CI [0.745, 0.795], $p_{\mathrm{adj}}<0.001$) have lower odds of accepting new contributions. This may reflect stricter review practices or higher expectations for new contributions. In contrast, repository age is positively associated with PR acceptance (OR = 1.077, 95\% CI [1.040, 1.116], $p_{\mathrm{adj}}<0.001$). This suggests that older repositories have more established contribution guidelines and development practices. However, repository stars and the number of open PRs are negatively associated with the likelihood of PR acceptance but do not show statistically significant associations ($p_{\mathrm{adj}}>0.05$).

PR-level characteristics also show clear effects. PRs with descriptions (OR = 8.082, 95\% CI [6.213, 10.512], $p_{\mathrm{adj}}<0.001$) and references to existing issues (OR = 4.176, 95\% CI [3.877, 4.498], $p_{\mathrm{adj}}<0.001$) are much more likely to be merged. This pattern indicates that description of the proposed changes and reference to existing project needs may help reviewers understand the purpose of a PR. Similarly, PRs with documentation files (OR = 1.268, 95\% CI [1.188, 1.353], $p_{\mathrm{adj}}<0.001$) have higher odds of merge likelihood, possibly because such changes are easier to review or involve fewer implementation risks. PRs with more initial commits also have higher odds of being merged (OR = 1.203, 95\% CI [1.119, 1.294], $p_{\mathrm{adj}}<0.001$).

In contrast, PRs with dependency file changes (OR = 0.651, 95\% CI [0.592, 0.715], $p_{\mathrm{adj}}<0.001$) or configuration file changes (OR = 0.834, 95\% CI [0.757, 0.918], $p_{\mathrm{adj}}<0.001$) have lower odds of being merged. Such changes may raise compatibility concerns or affect how a project runs, which could lead to closer review. Similarly, PRs with more code additions have lower merge odds (OR = 0.962, 95\% CI [0.947, 0.978], $p_{\mathrm{adj}}<0.001$). This indicates that larger code changes may raise concerns about their suitability for integration.

Interestingly, while PRs with descriptions have higher odds of being merged, longer descriptions show the opposite pattern (OR = 0.741, 95\% CI [0.719, 0.764], $p_{\mathrm{adj}}<0.001$). Longer titles also correspond to lower merge odds (OR = 0.906, 95\% CI [0.838, 0.980], $p_{\mathrm{adj}}=0.020$). These findings suggest that clear information about a PR is important, but additional details do not necessarily improve its chances of a merge. Finally, code deletions and the presence of test, source, or CI files do not show statistically significant relationships with the merge outcome ($p_{\mathrm{adj}}>0.05$). Based on the above analyses, we derive the answer to RQ4 as follows:

\newtcolorbox{rq4answer}{
    colback=gray!10,
    colframe=black!100,
    boxrule=0.5pt,
    arc=0pt,
    width=\columnwidth,
    left=0pt,
    right=0pt,
    top=0pt,
    bottom=0pt
}

\begin{rq4answer}
\textbf{Answer to RQ4:} PRs with descriptions, issue references, documentation changes, and more initial commits are more likely to be accepted, while larger changes and longer titles and descriptions are less likely to be accepted. Contributor history and repository characteristics also matter, as first-time contributors and repositories with higher historical rejection rates have lower chances of PR acceptance.
\end{rq4answer}

\section{Implications}\label{sec: implication}
Our findings offer practical implications for maintainers, practitioners, coding agent builders, and researchers.
\par\smallskip
\noindent\textbf{Implications for Maintainers.} Our findings show that submission-time  information can help predict PR merge outcomes. However, rejected PRs remain difficult to identify, even when models achieve high accuracy and low calibration errors. Maintainers should therefore avoid treating a high predicted merge probability as a sign that a PR is ready to merge. Instead, they can use these predictions to prioritize PRs for review. Maintainers should still review the proposed changes before making final merge decisions.

\par\smallskip
\noindent\textbf{Implications for Practitioners and Agent Developers.} Our regression results show that agent-authored PRs with descriptions and issue references have higher merge odds. In contrast, longer titles and descriptions are linked to lower merge odds. These findings suggest that practitioners and coding agent builders should encourage concise and informative PR descriptions. Developers can guide coding agents to explain the purpose of a PR and reference relevant issues without unnecessary details.

We also find that PRs with dependency or configuration file changes have lower merge odds, while those with documentation changes have higher merge odds. These findings do not suggest that developers should avoid necessary dependency or configuration changes. Instead, practitioners may benefit from reviewing such changes more carefully before submission. Coding agent builders can also guide agents to explain the purpose and potential impact of dependency and configuration changes.

\par\smallskip
\noindent\textbf{Implications for Researchers.} Researchers should consider different aspects of a PR when developing models to predict agent-authored PR outcomes. They should also account for class imbalance. High accuracy and overall F1 scores may hide poor performance on rejected PRs. Thus, balanced accuracy, AUC, and class-specific metrics are important for model evaluation. To improve generalization, they should consider diverse repositories and coding agents during training and avoid relying on patterns specific to a particular repository or agent. In addition, our regression results identify factors linked to PR merge outcomes, but these relationships do not establish causality. Future research could examine whether changes to these factors directly affect merge decisions.

\section{Threats to Validity}\label{sec: threats}
\par\smallskip
\noindent\textbf{Internal Validity.}
Our study relies on the \textit{AIDev} dataset. We collect submission-time information through the GitHub API and local repository clones. However, some repositories may have been deleted or made private, which could limit access to their historical information and affect feature extraction. We also use KNN imputation to handle missing values. Since imputed values may differ from the original values, they affect prediction performance and regression estimates.

\par\smallskip
\noindent\textbf{External Validity.}
We consider only 65,745 agent-authored PRs from 5,851 GitHub repositories with more than 100 stars. There are six coding agents, and they include only PRs with known outcomes. Thus, our findings may not generalize to repositories with fewer than 100 stars, private repositories, other coding agents, or PRs that remain open. Furthermore, coding agents and their development practices continue to evolve, which may limit the applicability of our findings to future agent-authored PRs.

\par\smallskip
\noindent\textbf{Conclusion Validity.}
We evaluate ML classifiers through cross-validation and examine their generalization across repositories, unseen coding agents, and later PRs. We also apply statistical tests and repository-clustered bootstrapping to assess the significance and uncertainty of our results. However, different ML models, preprocessing methods, or evaluation settings may produce different results. For regression analysis, we use AutoSpearman to reduce multicollinearity and a mixed-effects logistic regression model to account for differences across repositories. Nevertheless, unobserved factors may affect the estimated relationships. Thus, we interpret the identified factors as statistical associations rather than causal effects.

\section{Related Work} \label{sec: works}
Prior studies have examined technical and social factors related to PR acceptance. Gousios et al. \cite{gousios2014exploratory} found that changes to recently modified code were relevant to merge decisions. Tsay et al. \cite{tsay2014influence} highlighted the influence of technical factors and social relationships. Yu et al. \cite{yu2015wait} reported that contributor experience was positively related to merge likelihood, while PR comment counts showed a negative relationship. Rahman et al. \cite{rahman2014insight} identified differences in PR outcomes across repository maturity, project characteristics, and developer experience.

A few earlier studies have used these factors to predict PR outcomes. Dey et al. \cite{dey2020effect} developed a Random Forest (RF) model using technical and social features in NPM projects. Jiang et al. \cite{jiang2020ctcppre,jiang2021predicting} proposed CTCPPre, which combines code, text, contributor, and project features, and XGPredict, which uses project-specific data. Zhang et al. \cite{zhang2022pull2} used mixed-effects logistic regression to examine factors related to PR outcomes. Chen et al. \cite{chen2025predictor} proposed E-PRedictor, which combines PR, contributor, repository, and semantic features for early-stage prediction. 

A recent study by Pansuriya et al. \cite{pansuriya2026predicting} examined early prediction of PR acceptance and review effort for human- and agent-authored PRs. Their RF model achieved an AUC of only 0.676, while we achieved 0.84. Their low AUC suggests limited ability to distinguish between merged and rejected PRs.  

While prior studies have primarily focused on human-authored PRs, recent research has also examined agent-authored contributions. However, the reliability of early-stage predictions, their generalization to PRs from unseen repositories, coding agents, later PRs, and the factors associated with merge outcomes remain insufficiently explored for agent-authored PRs. Our study addresses these gaps through a systematic evaluation of early-stage prediction models and an analysis of factors linked to merge outcomes.

\section{Conclusion} \label{sec: conclusion}
In this paper, we have analyzed the early-stage prediction of agent-authored PR outcomes and the factors linked to their merge decisions. Our findings show that information available when a PR is fresh can help predict its outcome to a reasonable extent. However, rejected PRs remain difficult to identify, and prediction performance declines on unfamiliar data, particularly for unseen coding agents. Therefore, maintainers may use early predictions to prioritize review efforts, but these predictions should complement rather than replace actual review.

We also found that different aspects of a PR play important roles in predicting its outcome. In particular, PR descriptions, issue references, and documentation changes are linked to higher merge odds, while dependency and configuration changes and higher repository rejection rates are linked to lower merge odds. These findings will help developers better instruct coding agents and help agent builders identify areas for improvement. This may lead to PRs with higher chances of acceptance and reduce unnecessary review effort.

In future work, we will investigate why rejected PRs remain difficult to predict. Towards this, we will consider additional factors, such as code quality, test coverage, and repository-specific requirements. We will also explore ways to improve the reliability of predictions on unfamiliar PRs. In particular, we plan to identify features that remain useful under different conditions and examine how models can adapt to new unfamiliar contributions.

\bibliographystyle{IEEEtran}
\bibliography{ref}

\end{document}